\pdfoutput=1
\documentclass[11pt,a4paper]{article}

\usepackage[a4paper,margin=2.7cm,headheight=14pt]{geometry}
\usepackage[T1]{fontenc}
\usepackage{lmodern}
\usepackage{microtype}
\usepackage{amsmath,amssymb,mathtools,bm}
\usepackage{graphicx}
\usepackage{booktabs}
\usepackage{cite}
\usepackage{hyperref}
\usepackage{enumitem}
\usepackage{caption}
\usepackage{setspace}
\hypersetup{colorlinks=true,linkcolor=blue,citecolor=blue,urlcolor=blue}
\hypersetup{pdftitle={Surgery and collapse in the infrared continuation of non-linear sigma-model RG flows},pdfauthor={Rohit Dhormare},pdfsubject={Ricci flow surgery and infrared continuation of non-linear sigma models}}
\setlist[itemize]{leftmargin=2em,itemsep=2pt,topsep=4pt}
\numberwithin{equation}{section}

\title{\bfseries Surgery and collapse in the infrared continuation of\\[2pt]
non-linear $\sigma$-model RG flows}
\author{Rohit Dhormare\\
\small Dr.\ Babasaheb Ambedkar Marathwada University, India\\
\small \href{mailto:dhormaretheoreticalphysics@proton.me}{dhormaretheoreticalphysics@proton.me}}
\date{}

\begin{document}
\maketitle

\begin{abstract}
We study the infrared continuation of non-linear $\sigma$-model RG flows
through neckpinch and collapse singularities. We identify the weak-coupling
regime in which Ricci flow surgery is reliable and estimate corrections
from tunnelling and worldsheet instantons. A numerical study of $S^3$
dumbbell geometries supports the tunnelling estimate. We show that
dimensional collapse can retain gapless infrared degrees of freedom,
leading to a continuation prescription beyond standard surgery.
\end{abstract}


\section{Introduction}

The one-loop renormalization-group (RG) flow of the target-space metric of a
two-dimensional non-linear $\sigma$-model is Ricci flow
\cite{Friedan1980,Friedan1985}. A positively curved target shrinks towards the
infrared. As its radius decreases, the dimensionless coupling
$\alpha'/r^2$ increases and the metric description eventually enters a
strong-coupling regime. For a target with a neck, the geometric flow can
develop a neckpinch at finite RG time.

The relation between finite-time extinction and strong-coupling scales, including
the three-dimensional bound obtained from the Colding--Minicozzi width inequality,
was studied in our earlier work \cite{Dhormare2026}. The present paper addresses
a separate question: whether Ricci flow surgery gives the correct infrared
continuation of the worldsheet theory near a neckpinch.

In three dimensions, Ricci flow with surgery gives a way to continue the
geometric evolution past such a singularity \cite{PerelmanSurgery,MorganTian}.
One stops the flow before the neck radius reaches zero, cuts across the
central two-sphere, attaches caps, and continues the flow on the resulting
pieces. The construction is geometric: it changes the topology of the target
at a prescribed scale. The canonical singular Ricci flow is obtained as a
limit of surgery flows and has a uniqueness theory
\cite{KleinerLott,BamlerKleiner,Haslhofer}. None of these mathematical
statements by itself establishes that the same cut is valid for the
worldsheet quantum field theory.

The issue is physical. The RG equation for the metric does not contain a
rule for cutting the target. A cut can describe the infrared theory only
when the degrees of freedom removed with the neck have a negligible effect.
This question can be addressed in a controlled regime. If the neck radius
at the surgery scale satisfies $r_s^2\gg\alpha'$, the cut occurs at weak
coupling. The local flow is then reliable, and the effects not captured by
the cut can be estimated. If the neck is not cut, its spherical sector
eventually becomes strongly coupled. For a round $S^2$ this sector is the
$O(3)$ non-linear $\sigma$-model, whose mass gap is known exactly
\cite{Hasenfratz1990O3,Hasenfratz1990ON}.

The aim of this paper is to compare these two descriptions. The main points
are as follows.
\begin{itemize}
\item A neck of radius $r_s$ is cut while the flow is weakly coupled when
$r_s^2\gg\alpha'$. The remaining RG time to the one-loop pinch is
$N_s=r_s^2/\alpha'$. The two-loop correction is
$-\ln(1+r_s^2/\alpha')$.
\item The leading effects omitted by the cut are tunnelling across the neck
and instantons wrapping its $S^2$. Their estimated weights are
$e^{-\kappa L}$ and $e^{-2r_s^2/\alpha'}$, respectively. The cap dependence
is further suppressed by the added cylindrical length.
\item A neckpinch and a collapse need not have the same infrared
interpretation. In particular, the round product $S^2\times S^1$ leaves a
gapless compact boson after the $S^2$ sector becomes massive. Removing the
whole component would therefore be incorrect.
\end{itemize}

We work with three-dimensional target spaces and, unless stated otherwise,
set the theta angle and the $H$-flux to zero. The perturbative analysis is
one loop, with the two-loop metric beta function included where useful.
The limitations of the argument, especially the assumption about
decoupling after the narrow part of the neck becomes strongly coupled, are
collected in section~\ref{sec:limits}.

\section{One-loop flow and the surgery window}

\subsection{The neck in RG variables}

Consider a map $X:\Sigma\rightarrow(M^3,g)$ with action
\begin{equation}
S[X]=\frac{1}{4\pi\alpha'}\int_\Sigma
g_{ij}(X)\,\partial_aX^i\partial^aX^j\,d^2\sigma .
\label{eq:action}
\end{equation}
With $\ell=\ln(\Lambda/\mu)$ increasing towards the infrared, the one-loop
metric flow is
\begin{equation}
\frac{\partial g_{ij}}{\partial\ell}=-\alpha' R_{ij}.
\label{eq:rg}
\end{equation}
Equivalently, with $t=\alpha'\ell/2$, this is Hamilton's Ricci flow
$\partial_tg=-2\,\mathrm{Ric}(g)$.

On a round cylinder $S^2(r)\times\mathbb R$, the Ricci tensor is
$R_{ij}=r^{-2}g_{ij}$ along the sphere and vanishes in the axial direction.
Only the sphere radius runs:
\begin{equation}
\frac{d r^2}{d\ell}=-\alpha',\qquad
r^2(\ell)=\alpha'(\ell_*-\ell),\qquad
\ell_*=\frac{r_0^2}{\alpha'}.
\label{eq:radius}
\end{equation}
Thus
\begin{equation}
\alpha' R=\frac{2}{\ell_*-\ell},\qquad
\alpha'|\mathrm{Rm}|_{\max}=\frac{1}{\ell_*-\ell}.
\label{eq:curvature}
\end{equation}
The minimal worldsheet instanton wraps the sphere once. Its action is
\begin{equation}
S_{\mathrm{inst}}(\ell)=\frac{\mathrm{Area}(S^2)}{2\pi\alpha'}
=\frac{2r^2}{\alpha'}=2(\ell_*-\ell).
\label{eq:instanton}
\end{equation}
The instanton action decreases by two units per RG e-fold. The one-loop
description is reliable when $\ell_*-\ell\gg1$.

A neck in an evolving three-manifold is not an exact cylinder. Near a
Type-I neckpinch, however, its local radius has the scaling
$r^2\simeq 2(T-t)$, in agreement with (\ref{eq:radius}) after converting
to RG time \cite{HamiltonSingularities,AngenentKnopf}. The neck region has
width of order its radius, up to a slowly varying factor. The cylindrical
calculation therefore gives the local scale estimate near the pinch.

\subsection{The two-loop correction}

For the bosonic $\sigma$-model, the two-loop metric beta function is
\begin{equation}
\beta_{ij}=\alpha'R_{ij}
+\frac{\alpha'^2}{2}R_{iklm}R_j{}^{klm},
\qquad
\partial_\ell g_{ij}=-\beta_{ij}
\label{eq:beta2}
\end{equation}
in the convention used here \cite{MetsaevTseytlin}. On a round two-sphere,
$R_{iklm}R_j{}^{klm}=2r^{-4}g_{ij}$. Writing $x=r^2/\alpha'$ gives
\begin{equation}
\frac{dx}{d\ell}=-\left(1+\frac{1}{x}\right),
\qquad
\ell_*-\ell=x-\ln(1+x).
\label{eq:twoloop}
\end{equation}
In terms of $g_O=2\pi\alpha'/r^2$, this reproduces the universal two-loop
beta function of the $O(3)$ model in this scheme:
\begin{equation}
\frac{dg_O}{d\ell}=\frac{g_O^2}{2\pi}
+\frac{g_O^3}{4\pi^2}.
\end{equation}
The two-loop term reduces the RG interval to the pinch by
$\ln(1+x)$.

\subsection{Surgery in RG variables}

Perelman's surgery is performed on an $\varepsilon$-neck: a region close to
a round cylinder, with length at least of order $2r_s/\varepsilon$ and
radius $r_s$. The central two-sphere is removed and a cap is attached to
each side. Let $\ell_s$ denote the RG time at which the cut is made. The
remaining number of e-folds before the cylindrical pinch is
\begin{equation}
N_s\equiv\ell_*-\ell_s=
\frac{r_s^2}{\alpha'}\quad\text{(one loop)},\qquad
N_s=x_s-\ln(1+x_s)\quad\text{(two loops)},
\label{eq:Ns}
\end{equation}
where $x_s=r_s^2/\alpha'$. At one loop,
$\alpha'|\mathrm{Rm}|_{\max}\simeq N_s^{-1}$ at the cut. Hence surgery
takes place in the weakly coupled regime precisely when
\begin{equation}
r_s^2\gg\alpha'.
\label{eq:window}
\end{equation}

This identifies the physical meaning of the surgery scale. The canonical
Ricci flow through singularities is obtained by taking the surgery scale
to zero. In the $\sigma$-model variables this is the limit
$r_s^2/\alpha'\rightarrow0$. At fixed nonzero $\alpha'$, that limit lies
outside the weak-coupling window. The canonical geometric flow is therefore
the classical $\alpha'\rightarrow0$ limit of the continuation considered
here. At finite $\alpha'$, the surgery scale cannot be taken arbitrarily
small while keeping the metric description perturbative.

\section{Effects omitted by surgery}

Away from the neck, surgery leaves the target metric unchanged. Consequently,
the local perturbative expansion in $\alpha'$ is the same on both sides of
the cut. The difference comes from configurations that explore the neck or
wrap its two-sphere. We estimate these effects separately.

\subsection{Tunnelling through the neck}

At one loop, the effective action for the metric and dilaton can be written
in terms of Perelman's functional
\begin{equation}
\mathcal F[g,\Phi]=\int_M(R+|\nabla\Phi|^2)e^{-\Phi}\,dV.
\end{equation}
Set $e^{-\Phi/2}=u$ and impose $\int_Mu^2\,dV=1$. Minimising over the
dilaton gives the eigenvalue problem
\begin{equation}
-4\Delta u+Ru=\lambda u,\qquad
\lambda=\inf\mathcal F.
\label{eq:perelman}
\end{equation}
The corresponding lowest-order dilaton weight is $e^{-\Phi}=u^2$.
We use the ground state of (\ref{eq:perelman}) to estimate how strongly
the target-space zero mode samples the neck. The eigenvalue $\lambda$ is
also the monotone quantity associated with this variational problem
\cite{PerelmanEntropy,Oliynyk2005,Tseytlin2007}.

On a cylindrical neck of radius $r_s$, the scalar curvature is
$R=2/r_s^2$. For a mode varying only along the cylinder, (\ref{eq:perelman})
reduces to
\begin{equation}
u''=\kappa^2u,\qquad
\kappa=\sqrt{\frac{1}{2r_s^2}-\frac{\lambda}{4}}
\simeq\frac{1}{\sqrt{2}\,r_s},
\label{eq:kappa}
\end{equation}
where the last estimate applies when the curvature term dominates the
eigenvalue correction. An Agmon-type estimate then gives an amplitude
proportional to $e^{-\kappa L}$ for propagation across a neck of length
$L$ \cite{Agmon}. In a dumbbell geometry this suppression appears in the
splitting between the lowest even and odd modes. If $\lambda_{\rm before}$
is the lowest eigenvalue on the connected dumbbell and
$\lambda_{\rm after}$ is that of one capped component, the expected
scaling is
\begin{equation}
\Delta\lambda\equiv\lambda_{\rm after}-\lambda_{\rm before}
\propto e^{-\kappa L}.
\label{eq:splitting}
\end{equation}

The cap dependence is controlled by the same decay rate. If the cap
contains an additional cylindrical segment of length $kr_s$ before it
closes, the ground state must propagate farther before it can sense the
closing. We therefore expect
\begin{equation}
\lambda_{\rm after}(k)-\lambda_{\rm after}(\infty)
\propto e^{-\kappa(L+2kr_s)}.
\label{eq:cap}
\end{equation}
The factor of two accounts for the two sides of the added cylindrical
segment in the comparison.

\subsection{Instantons on the neck sphere}

A worldsheet instanton that wraps the neck two-sphere once has action
$S_{\rm inst}=2r_s^2/\alpha'$ at the surgery scale. Its weight is
\begin{equation}
e^{-S_s},\qquad S_s=\frac{2r_s^2}{\alpha'}=2N_s
\label{eq:neckinst}
\end{equation}
at one loop. Such configurations are present in the connected target and
are absent after the neck sphere has been removed. For orientation, the
weight is approximately $4.5\times10^{-5}$ at $N_s=5$ and
$2\times10^{-9}$ at $N_s=10$.

\subsection{Combined estimate}

The leading non-perturbative difference between the original and surgered
descriptions is therefore estimated by
\begin{equation}
\epsilon_{\rm surg}\sim e^{-\kappa L}+e^{-2N_s}.
\label{eq:error}
\end{equation}
For an $\varepsilon$-neck with $L\gtrsim2r_s/\varepsilon$, the first term
obeys
\begin{equation}
e^{-\kappa L}\lesssim e^{-\sqrt{2}/\varepsilon}
\end{equation}
when the leading approximation $\kappa\simeq1/(\sqrt{2}r_s)$ is used.
For $\varepsilon=0.1$ and $N_s=10$, both contributions are below
$10^{-6}$. The two terms have different origins: the tunnelling term is
controlled by the neck length in units of its radius, while the instanton
term is controlled by the neck radius in string units. The cap correction
is smaller than the tunnelling contribution in the regime tested below.

\section{Numerical test on dumbbell geometries}

We test the eigenvalue estimates (\ref{eq:kappa})--(\ref{eq:cap}) on a
symmetric family of metrics on $S^3$,
\begin{equation}
ds^2+ \phi(s)^2d\Omega_2^2,
\end{equation}
where $s$ is arclength from one pole. The scalar curvature is
\begin{equation}
R=-4\frac{\phi''}{\phi}
+2\frac{1-(\phi')^2}{\phi^2}.
\label{eq:scalar}
\end{equation}
The model dumbbell has two unit-radius bulbs. Each bulb consists of a
hemisphere followed by a smooth trumpet that narrows to the neck. The
central cylinder has radius $r_s$ and length $L$. Surgery cuts the
cylinder at its midpoint. Each resulting piece is capped by a cylinder
of length $kr_s$ and a hemisphere of radius $r_s$.

\begin{figure}[t]
\centering
\includegraphics[width=0.82\textwidth]{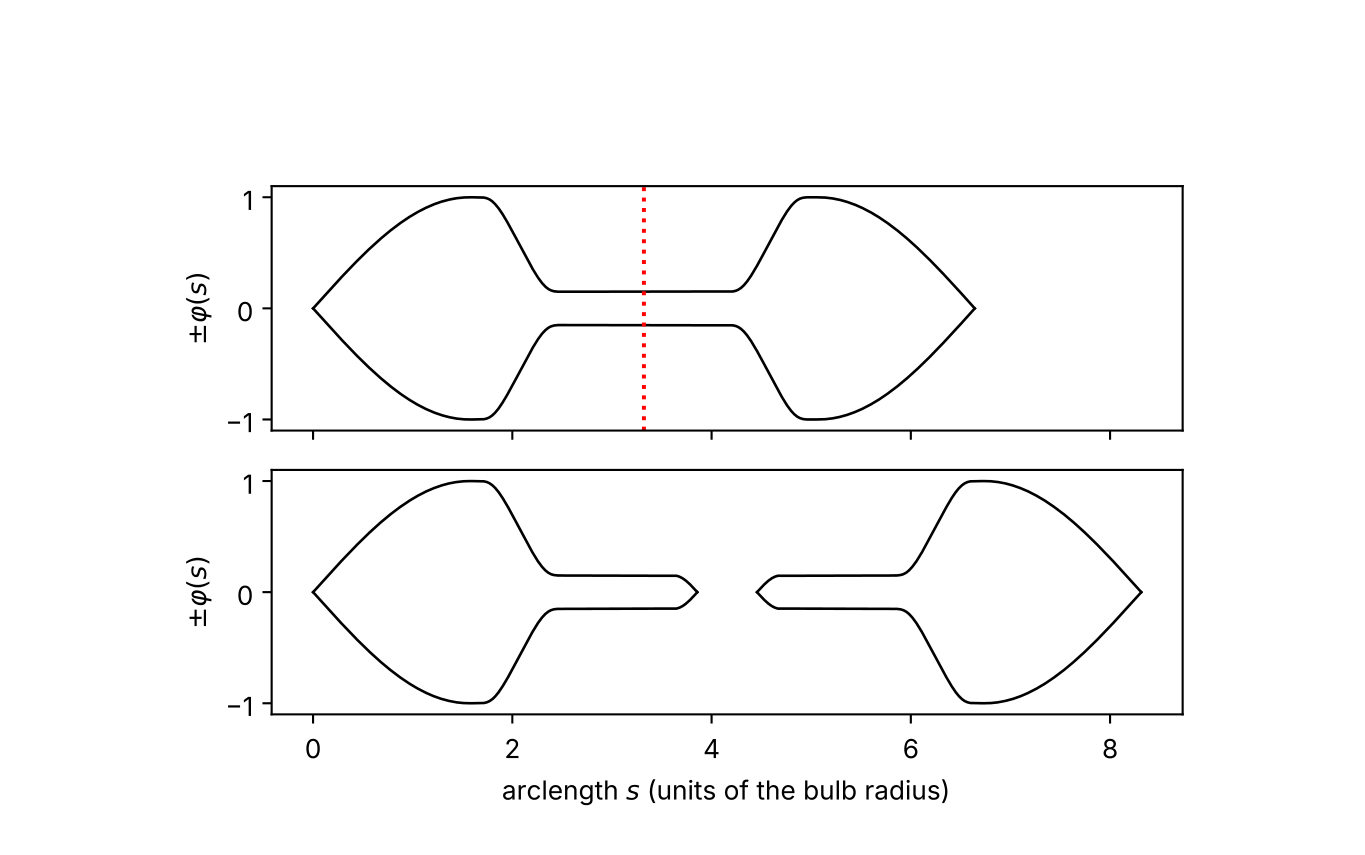}
\caption{Profile $\pm\phi(s)$ of the model dumbbell for $r_s=0.15$ and
$L=1.5$ (top), and the two pieces after surgery with caps of $k=2$
(bottom). The pieces are displaced for clarity.}
\label{fig:profile}
\end{figure}

The operator in (\ref{eq:perelman}) acts on functions of $s$, with radial
measure proportional to $\phi^2ds$. We solve the resulting generalised
eigenvalue problem using piecewise-linear finite elements. The numerical
method and mesh checks are described in appendix~\ref{app:numerics}.
We use
\[
r_s=0.10,\ 0.15,\ 0.20,\qquad
L=0.5,\ 1,\ 1.5,\ 2,\ 3,\qquad k=0,\ 2,\ 5.
\]

\begin{figure}[t]
\centering
\includegraphics[width=0.72\textwidth]{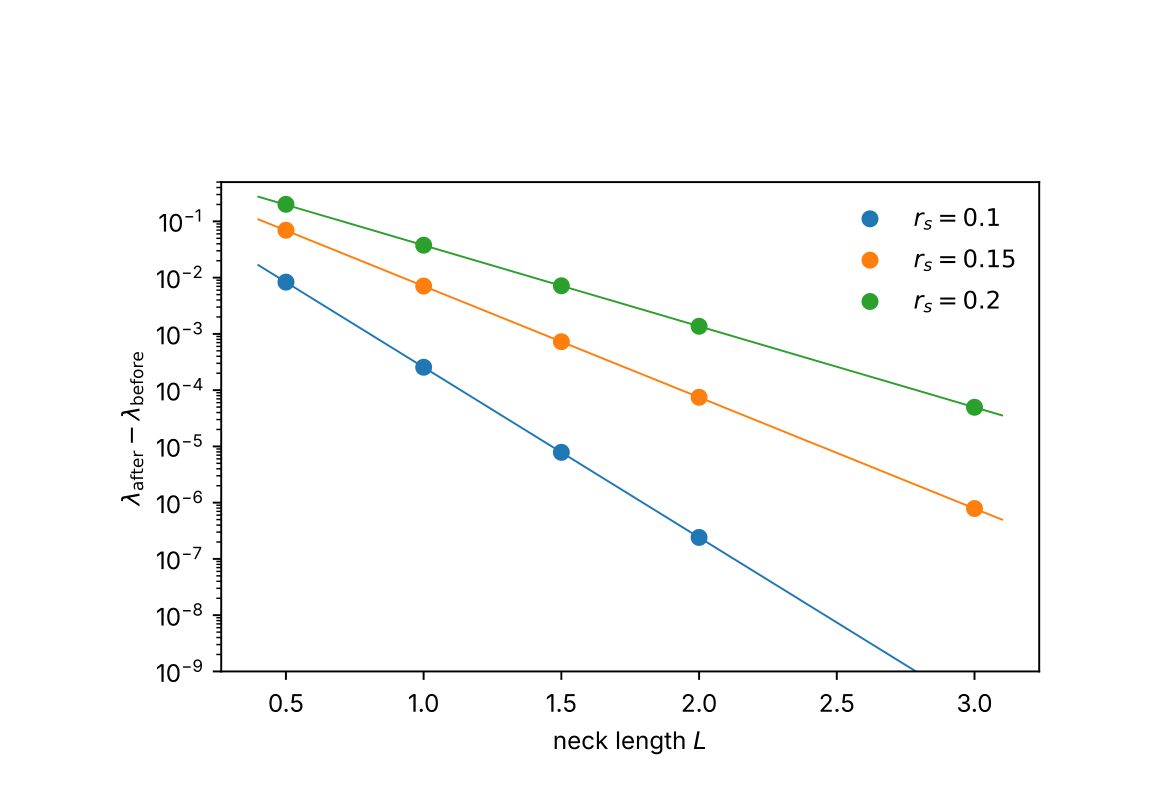}
\caption{The eigenvalue shift $\lambda_{\rm after}-\lambda_{\rm before}$
against neck length $L$. The points are numerical results. The straight
lines have slope $-\kappa$, with $\kappa$ evaluated from
(\ref{eq:kappa}) using the isolated-piece eigenvalue and with each line
anchored at one point. Values below $10^{-9}$ are not shown.}
\label{fig:tunnelling}
\end{figure}

\begin{table}[t]
\centering
\begin{tabular}{cccccc}
\toprule
$r_s$ & $\lambda_{\rm after}$ & $\kappa$ (pred.) & $\kappa$ (fit.)
& $\Delta\lambda$ & cap shift ($k=0$)\\
\midrule
0.10 & 5.9290 & 6.9655 & 6.9653 & $7.8\times10^{-6}$ & $8.6\times10^{-7}$\\
0.15 & 6.0049 & 4.5520 & 4.5525 & $7.3\times10^{-4}$ & $8.4\times10^{-5}$\\
0.20 & 6.0346 & 3.3153 & 3.3166 & $7.2\times10^{-3}$ & $8.9\times10^{-4}$\\
\bottomrule
\end{tabular}
\caption{Numerical test of surgery on the model dumbbell. The value
$\lambda_{\rm after}$ is for the capped piece with $k=5$. The fitted
$\kappa$ is obtained from $\ln\Delta\lambda$ versus $L$ for $L\geq1$.
The last two columns are evaluated at $L=1.5$. For $k=2$, the cap shifts
are $5.3\times10^{-8}$, $5.4\times10^{-6}$, and $6.1\times10^{-5}$
for the three radii, respectively.}
\label{tab:numerics}
\end{table}

The numerical results support three observations.
\begin{itemize}
\item \textit{Tunnelling.} The shift $\Delta\lambda$ is positive in all
15 cases and decreases exponentially with $L$. The fitted decay rates
agree with (\ref{eq:kappa}) to $0.002\%$, $0.009\%$, and $0.04\%$ for
$r_s=0.10$, $0.15$, and $0.20$, respectively. Including the eigenvalue
correction matters: $1/(\sqrt{2}r_s)=7.07$ at $r_s=0.10$, whereas the
corrected prediction is $6.97$.
\item \textit{Cap dependence.} At $r_s=0.10$, the logarithm of the
$k=0$ cap shift changes by $3.4827$ when $L$ increases from $1$ to
$1.5$, and by the same amount when it increases from $1.5$ to $2$.
This agrees with $\kappa\Delta L=3.4827$. At $L=1.5$, the ratio of
the cap shifts for $k=0$ and $k=2$ is $16.4$, compared with
$e^{4\kappa r_s}=16.2$. The difference is at the level of the
prefactor.
\item \textit{Hierarchy.} In every case computed, the cap effect is
smaller than the tunnelling splitting.
\end{itemize}

This is a numerical test of the estimate for Perelman's operator on a
symmetric family of metrics. It is not a direct calculation in the
worldsheet $\sigma$-model. In particular, it does not independently
establish the identification of the eigenfunction weight with the
worldsheet zero-mode measure.

\section{The neck without surgery}

\subsection{The mass gap of the spherical sector}

If the neck is not cut, its $S^2$ sector is locally the $O(3)$ model, with
coupling $g_O=2\pi\alpha'/r^2$. Define $x=2\pi/g_O=r^2/\alpha'$.
The exact mass gap is
\begin{equation}
m=\frac{8}{e}\Lambda_{\overline{\rm MS}},
\qquad
\Lambda_{\overline{\rm MS}}
=\mu\,x(\mu)e^{-x(\mu)},
\end{equation}
where the two-loop coefficients are
$\beta_0=1/(2\pi)$ and $\beta_1=1/(4\pi^2)$
\cite{Hasenfratz1990O3}. Hence
\begin{equation}
m=\frac{8}{e}\,\mu\,x(\mu)e^{-x(\mu)}.
\label{eq:massgap}
\end{equation}
The one-loop estimate gives the exponential dependence, while the factor
of $x$ is the two-loop prefactor. Integrating the two-loop metric flow
(\ref{eq:twoloop}) gives
$e^{-\ell_*}=(1+x_0)e^{-x_0}$. This differs from the prefactor
$x_0e^{-x_0}$ in (\ref{eq:massgap}) by a relative correction of order
$1/x_0$, beyond the accuracy of the metric flow at this order.

A real neck is only approximately cylindrical. If its radius varies
slowly along an axial coordinate $z$, so that $|r'|\ll1$ and
$|rr''|\ll1$, each slice has a local strong-coupling scale
$\ell_*(z)=r(z)^2/\alpha'$. The narrowest slices reach strong coupling
first. At that stage the strongly coupled region is narrow compared with
the full neck, with width of order a few local radii up to the slowly
varying factor discussed in section~2.

\subsection{Decoupling of the two sides}

Once the narrow part of the neck becomes massive, communication between
the two bulbs must pass through the remaining neck. For states below the
barrier, the estimated amplitude is $e^{-\kappa L'}$, where $L'$ is the
remaining neck length. Since the curvature term in
(\ref{eq:perelman}) grows as the radius decreases, the barrier becomes
stronger as the neck shrinks.

We make the following assumption.

\medskip
\noindent\textbf{Assumption A.} The suppression of propagation across the
neck persists after its narrowest region has entered the strongly coupled
regime.

\medskip
Under this assumption, the two sides decouple in the infrared up to
corrections of order $e^{-\kappa L'}$. The resulting infrared theory is
then the product of the theories on the two capped pieces, within the
error estimate of section~3. This is the physical statement implemented
by surgery. The assumption is plausible because the barrier increases as
the neck shrinks, but it does not follow from the one-loop metric flow.
The cap dependence remains suppressed as in (\ref{eq:cap}).

\section{Pinch and collapse}

Surgery also removes closed components. In the geometric construction, a
component that is sufficiently close to a round $S^3/\Gamma$, or is covered
by $\varepsilon$-necks, can be discarded \cite{MorganTian}. For the
$\sigma$-model, this is justified only if the component has a trivial
infrared theory. The following examples show why collapse and pinch must
be distinguished.

\subsection{Round $S^3/\Gamma$}

The $O(4)$ model on $S^3$ has a unique vacuum and a mass gap
\cite{Hasenfratz1990ON}. Its infrared central charge is therefore zero.
We assume the same conclusion for a free quotient $S^3/\Gamma$: in
infinite worldsheet volume, maps from the plane lift to the cover.
Under this assumption, discarding such a component does not remove
gapless infrared degrees of freedom.

\subsection{The round product $S^2\times S^1$}

For the product metric, the Ricci tensor has no component along the circle.
The circle circumference $C$ remains fixed while the $S^2$ factor shrinks.
The volume tends to zero and the curvature diverges in the spherical
directions; geometrically, the product collapses onto the circle in the
Gromov--Hausdorff sense.

The worldsheet theory factorises exactly into the $O(3)$ model on $S^2$
and a free compact boson on $S^1$. The spherical sector is massive, but
the compact boson remains gapless. Thus
\begin{equation}
c_{\rm IR}=1.
\label{eq:cir}
\end{equation}
The strong-coupling scale of the spherical sector is not the end of the
full theory. A compact boson with circumference $C$ remains in the
infrared. A prescription that discards the entire component therefore
loses a non-trivial infrared theory.

\subsection{Breaking the circle isometry}

The gapless boson is protected by the $U(1)$ isometry of the circle.
Consider a weak modulation of the sphere radius,
\begin{equation}
r^2(z)=\bar r^2+a\cos(qz),\qquad q=\frac{2\pi}{C}.
\label{eq:modulation}
\end{equation}
The local $O(3)$ mass gap, and hence the vacuum energy of the massive
sector, varies with $z$. For $a\lesssim\alpha'$, this induces a potential
for the circle coordinate $X$ of the form
\begin{equation}
V(X)\sim \frac{a}{\alpha'}m^2\cos(qX).
\label{eq:potential}
\end{equation}
The scaling dimension of the first harmonic is
\begin{equation}
\Delta_1=\frac{\alpha' q^2}{2}
=\frac{2\pi^2\alpha'}{C^2}.
\label{eq:dimension}
\end{equation}
For $C\gg\sqrt{\alpha'}$, this operator is strongly relevant. The boson
is then localised near a minimum of the potential. Expanding around that
minimum, with canonically normalised field $X/\sqrt{2\pi\alpha'}$, gives
the parametric mass estimate
\begin{equation}
M\sim m q\sqrt{a}
=\frac{2\pi\sqrt{a}}{C}\,m,
\qquad a\lesssim\alpha'.
\label{eq:bosonmass}
\end{equation}
The numerical coefficient is not determined here. The estimate shows
that the boson is parametrically lighter than the massive spherical
sector that generates its potential. This separation of scales is what
allows the local mass gap to be treated as a background for $X$.

For a modulated product, the narrowest spherical slice reaches zero
radius first. If the modulation is resolved at the surgery scale, the
geometric flow is expected to form a neckpinch there; surgery cuts the
circle and produces a geometry with a trivial infrared theory. If the
modulation is too small to be resolved, the component is covered by
necks and is discarded. In either case the surgery description gives a
trivial infrared theory, in agreement with the lifting of the boson in
(\ref{eq:bosonmass}). The exactly symmetric product is different:
the $U(1)$ isometry protects the boson, and Ricci flow preserves the
isometry. The disagreement is therefore tied to the symmetry, not to a
generic small deformation.

\subsection{A continuation rule}

The examples above suggest the following rule for continuing the
$\sigma$-model RG flow beyond the scale at which the target metric
description becomes singular:
\begin{enumerate}[label=(\alph*),leftmargin=2em,itemsep=2pt]
\item Cut a neck while it is weakly coupled, with $r_s^2\gg\alpha'$.
\item Discard a closed component only if its infrared theory is trivial,
as in the $S^3/\Gamma$ example under the assumption stated above.
\item If a component collapses onto a lower-dimensional base, retain the
$\sigma$-model on that base. For $S^2\times S^1$, the base theory is a
compact boson on $S^1$. A weak breaking of the circle isometry generates
the gap estimated in (\ref{eq:bosonmass}).
\end{enumerate}
This rule does not alter the topological information supplied by surgery.
A component removed from the geometric flow is still recorded as a
summand. The additional requirement is that its infrared field theory
must be trivial before it can be omitted from the quantum theory.

\subsection{Topological terms}

The discussion so far assumes zero theta angle and no $H$-flux. A
$B$-field on the neck sphere induces the $O(3)$ theta angle
\begin{equation}
\theta=\frac{1}{2\pi\alpha'}\int_{S^2}B.
\end{equation}
At $\theta=\pi$, the $S^2$ sector is gapless and flows to the
$SU(2)_1$ theory \cite{AffleckHaldane}. The neck then does not become
massive in the way assumed above, and surgery does not describe the
infrared theory. For other values of $\theta$, the sector is gapped,
although the gap closes as $\theta\rightarrow\pi$.

There is a second exception. With $H$-flux at the fixed-point radius,
the $S^3$ model is the $SU(2)_k$ Wess--Zumino--Witten model
\cite{Witten1984}. It is conformal and does not undergo the metric
collapse described here. The appropriate flow then includes torsion
\cite{Oliynyk2006}.

\section{Assumptions and open questions}
\label{sec:limits}

The conclusions rely on several assumptions and estimates. First, the
metric flow is treated at one loop, with the two-loop correction included
for the round spherical sector. At strong coupling the target metric is
not a reliable variable; there we use the exact mass gap of the $O(3)$
model.

Second, the use of Perelman's ground state as the zero-mode weight follows
from the one-loop effective action and the corresponding dilaton
identification. We have not derived the tunnelling exponent directly from
the worldsheet path integral. The numerical calculation tests the
eigenvalue estimate for a symmetric family of target metrics, not this
worldsheet identification.

Third, Assumption~A, namely that the suppression of propagation across
the neck persists after the narrow region becomes strongly coupled, is
not proved. The increasing curvature barrier motivates the assumption,
but a controlled treatment of the strongly coupled neck is still needed.

Fourth, the numerical family is fixed and $SO(3)$-symmetric. We have not
evolved a general neck profile through the nonlinear flow and its
singularity. The modulation argument gives only the parametric scaling
of the induced boson mass; its coefficient is not known. We have also
not treated $\mathbb{RP}^3\#\mathbb{RP}^3$, whose collapse is onto an
interval rather than a circle.

Finally, the analysis is specific to three-dimensional targets. The
weak-coupling window extends to necks of the form $S^{n-1}\times\mathbb R$,
but the neck theory is no longer the $O(3)$ model and the exact mass-gap
input used here does not apply.

\section{Conclusions}

A neck can be cut in the $\sigma$-model while the metric flow is weakly
coupled, provided $r_s^2\gg\alpha'$. The cut then occurs
$r_s^2/\alpha'$ e-folds before the one-loop pinch, with the two-loop
correction given by (\ref{eq:Ns}). The effects omitted by surgery are
estimated by the tunnelling factor $e^{-\kappa L}$ and the instanton
weight $e^{-2r_s^2/\alpha'}$. The numerical dumbbell calculation supports
the predicted exponent and shows that cap dependence is smaller in the
family studied.

The interpretation changes when a component collapses rather than
pinches. A component can be discarded only if its infrared theory is
trivial. The symmetric product $S^2\times S^1$ leaves a compact boson
with $c_{\rm IR}=1$, so it cannot be removed as an empty component.
Breaking the circle isometry generates a relevant perturbation and lifts
that boson, with the parametric mass in (\ref{eq:bosonmass}).

The main unresolved point is Assumption~A. A direct analysis of an
exactly solvable deformation of the $O(3)$ model with a neck would test
whether decoupling survives the strongly coupled region. A second
question is how Perelman's entropy changes across surgery for a general
neck. Both are needed to turn the present continuation rule into a
more complete description of the infrared theory.

\section*{Declaration of competing interests}
The author declares that there are no known competing financial interests
or personal relationships that could have appeared to influence the work
reported in this paper.

\section*{Data availability}
The numerical results were obtained using the finite-element method
described in appendix~\ref{app:numerics}. The scripts are available from
the author on request.

\appendix
\section{Numerical method}
\label{app:numerics}

For the metric $ds^2+\phi(s)^2d\Omega_2^2$, the volume element is
$4\pi\phi^2ds$. The lowest eigenvalue of
(\ref{eq:perelman}) can be written as the Rayleigh quotient
\begin{equation}
\lambda=\min_u
\frac{\displaystyle\int
\left(4(u')^2+Ru^2\right)\phi^2\,ds}
{\displaystyle\int u^2\phi^2\,ds}.
\label{eq:rayleigh}
\end{equation}
For the unit round three-sphere, $\phi=\sin s$, $R=6$, and
$\lambda=6$.

We discretise (\ref{eq:rayleigh}) with piecewise-linear finite elements.
The mesh spacing is close to $5\times10^{-4}$, and $\phi^2$ and $R$
are evaluated at element midpoints. The bulbs are meshed identically
before and after surgery, so their discretisation errors cancel to a
large extent in $\Delta\lambda$. The generalised eigenvalue problem is
solved by shift-invert Lanczos iteration.

In the hemispherical region we use $R=6$ exactly. In the trumpet and
neck, derivatives of $\phi$ are obtained from the smooth profile
\begin{equation}
\phi=r_s+(1-r_s)\,[1-h(v)],\qquad v=s-\frac{\pi}{2},
\end{equation}
where $h$ is a smooth step function. The caps are exact: on the
cylindrical part, $\phi=r_s$ and $R=2/r_s^2$; on the hemispherical
part, $\phi=r_s\cos(\sigma/r_s)$ and $R=6/r_s^2$. The profile is
$C^1$ at the cap junction, where $R$ has a jump. This does not affect
the eigenvalue at the order considered.

For $r_s=0.15$, $L=1.5$, and $k=5$, the splitting is
$\Delta\lambda=7.275\times10^{-4}$. It is stable to better than one
part in $10^4$ for mesh spacings $10^{-3}$, $5\times10^{-4}$, and
$2.5\times10^{-4}$.

\end{document}